\documentclass[letterpaper,twocolumn,10pt]{article}
\usepackage{usenix}
\usepackage{amsmath,amssymb}
\usepackage{booktabs,tabularx,array}
\usepackage{enumitem}
\usepackage{pifont}
\usepackage{xspace}
\usepackage{flafter}
\usepackage{tikz}

\newcommand\blfootnote[1]{%
  \begingroup
  \renewcommand\thefootnote{}\footnote{#1}%
  \addtocounter{footnote}{-1}%
  \endgroup
}

\usetikzlibrary{arrows}
\tikzset{
  io node/.style={draw,rounded corners=1.5pt,align=center,inner sep=4pt,
    font=\normalsize,minimum height=0.68cm},
  io shared/.style={io node,fill=black!9},
  io private/.style={io node,fill=white},
  io data/.style={-latex,line width=0.8pt},
  io setup/.style={-latex,dashed,line width=0.7pt},
  io label/.style={font=\normalsize,align=center,fill=white,inner sep=1.5pt}
}
\hypersetup{pdfauthor={},pdftitle={Shale: Co-Virtualizing Memory and Layered Storage for Forkable MicroVM Agent Sandboxes}}
\newcommand{\sys}{Shale\xspace}
\newcommand{\code}[1]{\texttt{#1}}

\newcolumntype{Y}{>{\raggedright\arraybackslash}X}
\date{}
\title{\Large\bfseries \sys: Co-Virtualizing Memory and Layered Storage for Forkable MicroVM Agent Sandboxes}
\author{
{\rm Lanzheng Liu$^{1}$, Zhihao Zhang$^{2}$, Feng Wang$^{1}$, Jiwu Shu$^{2}$, Youyou Lu$^{2}$}\\
$^1$Meituan, Beijing, China \ \
$^2$Tsinghua University, Beijing, China
} % end author

\begin{document}
\maketitle
\thispagestyle{plain}

\begin{abstract}
AI agents increasingly run untrusted code in forkable microVM sandboxes that
require fast forking, high host density, and reusable snapshots.
Existing microVM stacks provide fast copy-on-write forking for guest memory,
but fail to offer the same sharing, write efficiency, and snapshot reuse across forks for writable, layered root filesystems behind isolated guest kernels.
We present \sys, a virtualization architecture that co-virtualizes microVM
memory and layered storage without modifying guest kernels or filesystems.
By unifying guest memory translation with layered storage at the virtual machine
monitor and hypervisor boundary, \sys lazily maps multi-layer images directly
into guest-physical space via a shared composition index, eliminating per-sandbox
block devices and image flattening.
At this same boundary, \sys introduces file-backed direct-access (DAX)
copy-on-write, using source-aware Extended Page Table routing to redirect
modified shared pages into private sparse upper files rather than unreclaimable
anonymous RAM.
Finally, \sys coordinates capture and layer restacking to share initialized DAX
metadata via RAM snapshots and seal private uppers directly as read-only
layers.
Implemented on Linux/KVM and Firecracker and evaluated across real-world
sandbox workloads, \sys cuts burst fork latency by up to 15.4$\times$,
and improves concurrent sandbox
density by up to 3.1$\times$ on read-heavy and over 3.4$\times$ on write-heavy
workloads compared to layered block, NBD, reflink, thin-provisioning, and DAX
baselines.

\blfootnote{Lanzheng Liu (liulanzheng02@meituan.com). Zhihao Zhang (zhihaoz@tsinghua.edu.cn).}
% and *Youyou Lu (luyouyou@tsinghua.edu.cn) are the corresponding authors.}

\end{abstract}
\section{Introduction}
\label{sec:intro}
Agentic workflows and reinforcement learning (RL) rollouts increasingly run untrusted code in
microVM sandboxes, which isolate each instance with a dedicated guest kernel and
virtual devices~\cite{e2bruntime,agentenv,deepseekdsec,firecracker}.
To avoid multi-second fresh boots, platforms instantiate sandboxes by
\emph{forking} pre-warmed template snapshots~\cite{e2bruntime,agentenv,microsandbox}.
A coding agent, for example, forks a template, installs dependencies, captures
that state, and forks child sandboxes to test candidate fixes, repeating a
\emph{fork--execute--capture--fork} lifecycle.
These workloads demand (i)~low fork latency so on-demand creation does not
dominate useful work~\cite{e2bruntime,agentenv}, (ii)~high per-host sandbox
density to sustain tens of thousands of concurrent sandboxes within a fixed memory
budget~\cite{deepseekdsec}, and (iii)~isolated writes with lightweight capture
so each child inherits consistent memory, device, and filesystem state reusable
by subsequent forks.

Existing platforms handle memory forking via snapshots and RAM copy-on-write
(RAM COW)~\cite{reap,faasnap,microsandbox,sock,catalyzer,agentenv,e2bruntime},
but struggle to preserve these properties once each fork also needs an isolated,
writable root filesystem (rootfs).
To avoid copying full disk images, platforms either compose layered
images~\cite{overlaybd,acceleratedimage} or clone flattened images via host thin
provisioning (\code{dm-thin}) or reflinks
(\code{XFS-reflink})~\cite{dmthin,xfsreflink,ficlone,kata,cubesandbox}.
Exposing them over \code{virtio-blk}~\cite{tcmudesign,ublkdesign,deepseekdsec}
keeps host device or clone setup on the fork critical path, duplicates read-only
file data in private guest page caches, and requires separate disk capture
alongside memory snapshots~\cite{firecrackersnapshot}.
Alternatively, host OverlayFS over \code{virtiofs} direct-access (DAX) avoids block devices and
duplicate caches, but widens the host attack surface by routing untrusted
filesystem calls through a host daemon and kernel filesystem, while tying
snapshots to stateful mounts and FUSE handles~\cite{overlayfsdocs,virtiofs};
accordingly, it is excluded from Firecracker and largely unadopted by forkable
microVM sandbox platforms~\cite{firecrackerfaq,e2bruntime,agentenv,deepseekdsec}.

DAX mapping via \code{virtio-pmem} avoids both host block
devices and host-side filesystems by mapping a host backing file directly into
guest-physical space as virtual persistent memory (pmem), letting sandboxes
share host physical pages even on post-restore
reads~\cite{daxdocs,firecrackerpmem}.
However, using writable DAX for repeatedly forked, layered rootfs images exposes three limitations.
(i)~\emph{Layer composition slows every fork:} \code{virtio-pmem} expects
a single contiguous backing file, forcing image flattening or per-segment
mappings that scale with segment count~\cite{firecrackerpmem,dadi,overlaybd}.
(ii)~\emph{Pmem metadata erodes density:} each guest allocates a
\code{struct page} array across the entire pmem capacity, costing 16\,MiB of
guest RAM per GiB (4\,KiB pages, 64-byte descriptors) even for unused
space~\cite{fsdaxvmemmap}.
(iii)~\emph{Existing write isolation sacrifices reclaimability or sharing:}
isolating writes with private mappings traps modified disk pages in anonymous RAM 
(unreclaimable without swap) that must be exported before reuse~\cite{linuxproc},
whereas per-fork file clones break host page-cache sharing across sandboxes.
A guest-side union filesystem that pairs a read-only DAX lower with a writable
block upper~\cite{rund,trenv,trenvvm} sidesteps writable DAX, but copies whole
files on first write~\cite{overlayfsdocs}, reverts modified files to block I/O,
and still incurs full-capacity pmem metadata.

\begin{figure}[t]
  \centering
  \includegraphics[width=1\linewidth]{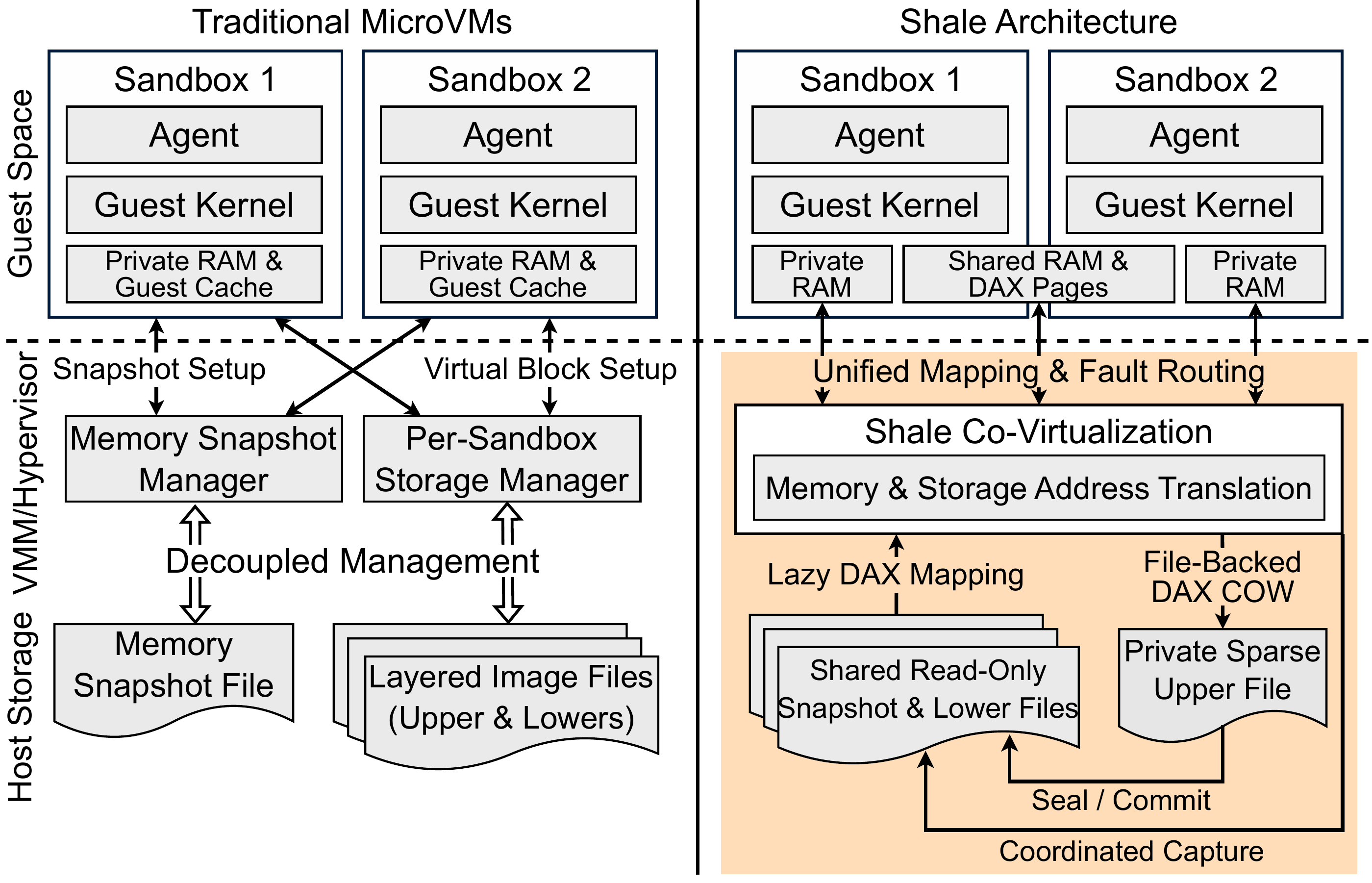}
  \vspace{-6mm}
  \caption{Traditional microVMs (left)
  versus \sys co-virtualization (right).}
  \label{fig:intro}
  \vspace{-4mm}
\end{figure}

We present \sys, a virtualization architecture that \emph{co-virtualizes} a
microVM's memory and layered storage (Fig.~\ref{fig:intro}).
\sys builds on the observation that once DAX maps storage into guest-physical space, memory
and layered storage meet at a single virtualization boundary: the virtual
machine monitor (VMM) and hypervisor can apply shared address mapping,
write-fault interception, and snapshot COW to layered disk state, while backing
memory-mapped writes directly with sealable storage layers rather than anonymous
RAM.
\sys realizes this architecture through three mechanisms while preserving
unmodified guest kernels, filesystem semantics, and standard virtual-device
interfaces.

First, \sys decouples logical layer composition from host block devices to
eliminate per-fork storage setup.
Because every sandbox sharing a read-only layer stack maps identical logical
disk ranges to the same lower-file offsets~\cite{dadi,overlaybd}, \sys builds an
immutable composition index once per stack and shares it across sandboxes.
The VMM uses this index to expose a single logical disk view, either via
\code{virtio-blk} for compatibility or lazily mapped \code{virtio-pmem} for
direct access, without flattening images or creating per-sandbox host block
devices.

Second, \sys decouples DAX write isolation from anonymous memory through
\emph{file-backed DAX COW}.
Because stores to read-only DAX pages still traverse the hypervisor's
memory-management path despite bypassing block I/O, \sys uses
\emph{source-aware Extended Page Table (EPT) routing} over fixed read-only
lower and writable upper views, intercepting the first write to shared lower
pages and rebinding their guest-physical translations to a private sparse upper
file without modifying host virtual memory areas (VMAs).
% coalescing sparse
% neighbors and sequential write batches to limit host virtual memory area
% fragmentation.
Only the first write to an unmodified lower page exits to the VMM; subsequent
stores, writes to pre-seeded logical-zero regions, host writeback, and
post-eviction reloads all resolve directly against the upper file with zero VMM
exits, keeping writes reclaimable and stored in reusable disk deltas.

Third, \sys coordinates snapshot memory and layered disk lifecycles through
\emph{coordinated capture and restacking}, addressing both pmem metadata
overhead and chained fork reuse.
Because guest pmem \code{struct page} descriptors reside in guest RAM and remain
largely static after initialization, snapshot RAM COW shares the initialized
descriptor baseline across forked children rather than paying full-capacity
metadata per sandbox.
At capture, \sys records consistent RAM and device state while sealing the
private sparse upper directly as a read-only layer, avoiding data copies, image
repacking, and anonymous-memory export so later forks reuse both memory and disk
state directly.

We implement \sys on Linux's Kernel-based Virtual Machine (KVM) subsystem and
unmodified Firecracker.
\sys achieves 24.2\,ms single-fork readiness and 75.7\,ms for 100 concurrent
forks, cutting burst latency by up to 15.4$\times$ over existing
baselines.
\sys further reduces pmem descriptor memory by up to 90\%,
improves concurrent sandbox
density by up to 3.1$\times$ on read-heavy workloads and over 3.4$\times$ under
write-heavy pressure,
while retaining at most 0.07\,MiB of anonymous RAM per 256\,MiB
written.
Across chained agent forks, \sys captures 256\,MiB of dirty state in 118\,ms
and sustains flat 17.3\,ms fork latency.
In summary, this paper makes three contributions:

\begin{itemize}[topsep=0pt,itemsep=1pt,partopsep=1pt,parsep=1pt,leftmargin=10pt]
  \item We analyze existing microVM storage stacks (\S\ref{sec:background}),
  quantifying how per-sandbox setup, duplicate guest caches, full-capacity DAX
  descriptors, and unreclaimable anonymous writes limit fork latency and host
  density.

  \item We design \sys (\S\ref{sec:design}), a co-virtualized architecture
  combining lazy in-VMM layer composition, KVM source-aware EPT routing for
  file-backed DAX COW, and coordinated RAM-snapshot COW with in-place upper
  sealing.

  \item We implement and evaluate \sys on Linux/KVM and unmodified Firecracker
  (\S\ref{sec:implementation}--\S\ref{sec:evaluation}), demonstrating lower
  fork latency, higher concurrent density, higher durable write throughput, and
  constant-latency chained forking over layered block, host-COW, and DAX
  baselines.
\end{itemize}
\vspace{-3mm}
\section{Background and Motivation}
\label{sec:background}

\subsection{Sandbox Execution and Forking}
Creating an independent child sandbox from a pre-warmed template or captured
snapshot (a \emph{fork}) resumes initialized execution state, yet each child
still needs private VM/device state and isolated writable storage.
Request bursts place per-fork setup on the latency-critical path, while high
concurrency makes duplicated memory and file caches the primary per-host density
bottleneck.

\begin{figure*}[t]
  \centering
  \includegraphics[width=1\linewidth]{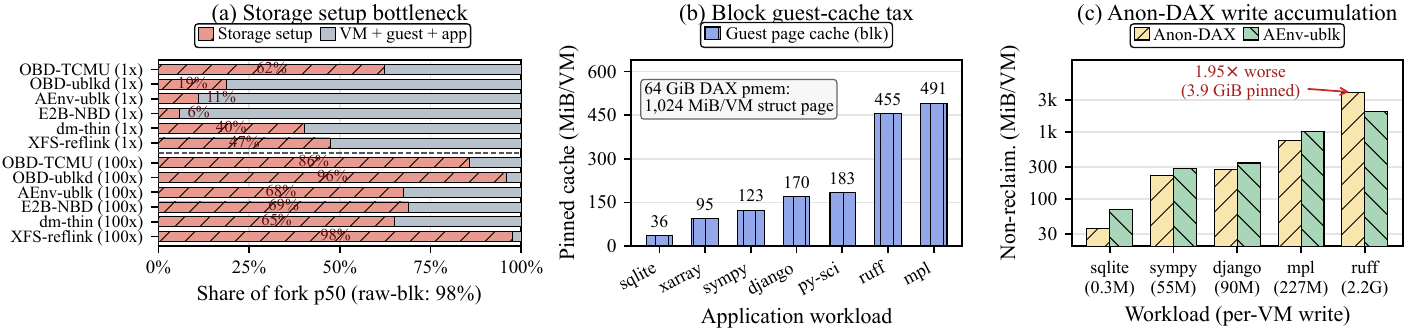}
  \vspace{-6mm}
  \caption{Storage bottlenecks of existing Firecracker microVM stacks on a
  64\,GiB layered image (setup in \S\ref{sec:eval-setup}):
  (a)~fork storage-setup share across single-fork (1$\times$) and 100-fork
  burst (100$\times$) baselines (OBD: OverlayBD, AEnv: AgentENV),
  (b)~pinned guest page cache on buffered \code{virtio-blk} for 7 representative
  workloads (mpl: Matplotlib), and (c)~non-reclaimable memory per VM under an 8\,GiB swap-off
  limit.}
  \label{fig:moti-bottlenecks}
  \vspace{-4mm}
\end{figure*}

Iterative agent workflows and multi-step rollouts extend this fork primitive into chained forking beyond initial template instantiation.
A forked sandbox may install packages, read datasets, modify its rootfs, and then be \emph{captured} as a snapshot for subsequent forks.
Each child must inherit matching memory, device, and filesystem state, then
diverge without mutating its parent or siblings.
The lifecycle is therefore \emph{fork--execute--capture--fork}: sharing must
persist across useful execution, and private filesystem updates must be
capturable for reuse in subsequent forks.

\vspace{-3mm}
\subsection{Layered Rootfs and Memory Sharing}
To avoid duplicating full rootfs images on disk, microVM platforms share
base storage across sandboxes in two main ways.
Layered root images separate immutable, shared \emph{lowers} from each
sandbox's private writable \emph{upper}: newer layers override older ones,
uncovered upper ranges inherit lower bytes, and explicit zero ranges mask older
data.
Representative, widely adopted block-layered image formats such as OverlayBD
implement this composition at block granularity, using a mapping index to
translate logical disk ranges to source-file extents~\cite{dadi,overlaybd}.
To attach these composed images to a microVM over \code{virtio-blk}, platforms
expose each sandbox's disk as a per-sandbox host block device via a Linux
userspace block framework, such as the Target Core Module in Userspace
(\code{TCMU})~\cite{tcmudesign} or the \code{io\_uring}-based userspace block
driver (\code{ublk})~\cite{ublkdesign,deepseekdsec} (e.g., OverlayBD's
OBD-ublkd and AgentENV's Rust \code{ublk} daemon AEnv-ublk over OverlayBD
layers~\cite{agentenv}), or pair a flattened base image with a sparse overlay
over Network Block Device (NBD; E2B-NBD~\cite{e2bruntime}).
Host kernel copy-on-write alternatives, such as Device Mapper thin-provisioning
snapshots (dm-thin)~\cite{dmthin} and filesystem reflinks
(XFS-reflink)~\cite{xfsreflink,ficlone},
instead clone flattened raw disk images per sandbox.

Sharing disk blocks does not automatically share host memory across running
sandboxes.
RAM snapshot COW shares pre-restore guest memory (kernel, runtime, application
state, and warmed caches), privatizing only pages dirtied by guest
writes~\cite{agentenv,e2bruntime,microsandbox}.
Once execution resumes, buffered \code{virtio-blk} reads populate each sandbox's
private guest page cache, duplicating immutable file data across VMs and
potentially caching it a second time on the host.

Direct-access (DAX) mapping eliminates this post-restore duplication by
bypassing the guest data cache and exposing host backing pages directly to the
guest~\cite{daxdocs}.
\code{virtio-pmem} exposes host files as a disk-shaped memory-mapped region,
whereas \code{virtiofs} DAX exposes files through host-file operations and
mapping-window negotiation~\cite{virtiofs}.
When sandboxes map the same host inode and offset, DAX shares one resident copy
in the host page cache, leaving only per-VM metadata and application buffers.
Because Linux keeps a separate page cache per host inode, however, per-VM
reflinked files cannot share host page cache even when they share on-disk
extents.

\vspace{-2mm}
\subsection{Limits of Existing Mechanisms}

\textbf{Storage setup and layer composition bottleneck burst forking and sharing.}
Even when a RAM snapshot eliminates guest boot, every child still requires a
writable disk view.
Fig.~\ref{fig:moti-bottlenecks}(a) compares storage backends on Firecracker
restoring a warmed snapshot over a 64\,GiB layered image (where VM restore takes
10--20\,ms).
Cloning a private sparse image (raw-blk) takes over a second (98\%
setup), while host-clone baselines (dm-thin and XFS-reflink) and
OBD-TCMU spend 40\%--62\% on single-fork setup.
Centralized userspace block daemons (OBD-ublkd, AEnv-ublk, and
E2B-NBD) avoid per-VM process startup and hold single-fork setup to
6\%--19\%, but under a 100-fork burst storage setup dominates every daemon
and host-clone baseline at 65\%--98\% of fork p50 (96\% on single-threaded
OBD-ublkd, 68\%--69\% on AEnv-ublk and E2B-NBD, and 98\% on
XFS-reflink \code{FICLONE} contention).
Pre-pooling devices only partially hides this latency while adding idle daemon
and pool memory (\S\ref{sec:eval-startup}).
Even without external devices, eagerly mapping a 2,056-segment layered image
adds 3.6\,ms per fork (85\,ms for 100 concurrent forks).

These bottlenecks stem from redundant storage virtualization: each
layered image is first exposed as a per-VM host block device (\code{ublk},
\code{TCMU}, \code{NBD}, or \code{dm-thin}), which the VMM then virtualizes
again as \code{virtio-blk/pmem}.
This extra indirection duplicates per-VM device registration, queues, and
buffers~\cite{tcmudesign,ublkdesign} alongside kernel clone-lock contention,
adding an I/O hop, orphan cleanup, and a deployment trilemma among
single-daemon blast radius, per-device process overhead, and pool-replenishment
contention.
Meanwhile, naive \code{virtio-pmem} requires one
contiguous backing region, so eagerly mapping disjoint layer segments scales
linearly with segment count and wastes work on untouched ranges.

\textbf{DAX eliminates guest cache duplication but incurs fixed metadata overhead.}
Under buffered \code{virtio-blk}, post-restore reads populate private guest
page caches, triggering RAM COW even for immutable files.
Across 15 durable sandbox workloads (7 representative cases in
Fig.~\ref{fig:moti-bottlenecks}(b)), each sandbox pins 22--491\,MiB in private
guest page cache that appears to the host as opaque anonymous memory and cannot
be reclaimed by host page-cache eviction.
Switching to \code{virtio-pmem} DAX eliminates this data-cache duplication
(keeping guest cache under 5\,MiB), but trades it for fixed full-capacity
metadata: fresh pmem attachment allocates a 64-byte \code{struct page}
descriptor for every 4\,KiB page across the entire exposed disk, including
unused space.
At 16\,MiB per GiB of capacity, a 64\,GiB rootfs costs 1,024\,MiB/VM of guest
RAM (Fig.~\ref{fig:moti-bottlenecks}(b))---more than double the worst-case block
page cache it eliminates.

The root cause is that host file-data sharing and pmem descriptor amortization
live in different memory domains.
DAX shares backing \emph{file} pages in the host page cache, whereas guest
\code{struct page} descriptors reside in \emph{guest RAM} and are initialized
when each VM attaches the pmem device; moreover, DAX associations and pinning
can still update descriptors on read-only files~\cite{linuxdax}.

\textbf{Writable DAX sacrifices reclaimability, sharing, or reusable capture.}
Because pmem writes are direct guest CPU stores to mapped pages rather than
block-I/O requests, the storage backend cannot intercept and redirect them to a private upper, and mutating
shared lower pages breaks isolation.
Isolating writes via \code{MAP\_PRIVATE} COW (Anon-DAX) traps every
modified disk page in unreclaimable host anonymous RAM.
As Fig.~\ref{fig:moti-bottlenecks}(c) shows under an 8\,GiB swap-off cgroup
limit, Anon-DAX saves memory on light-write tasks, but its
non-reclaimable footprint grows linearly with write volume and overtakes
AEnv-ublk on heavy builds: on Ruff, it pins 3.9 vs.\
2.1\,GiB/VM and hits out-of-memory (OOM) at just 2 VMs.

Standard Linux memory and storage interfaces leave a fundamental gap here:
(i)~\code{MAP\_PRIVATE} detaches modified pages from backing files, leaving the
host with no file-writeback path to evict them on swap-off microVM hosts,
breaking synchronous \code{fsync()} durability, and requiring dirty-RAM export
before a child's writes can become a reusable layer;
(ii)~mapping per-VM reflinked host files or block devices with \code{MAP\_SHARED} breaks host page-cache sharing across distinct
inodes;
(iii)~\code{userfaultfd} write-protection cannot synchronously intercept writes
to ordinary disk files~\cite{uffddocs}; and
(iv)~remapping individual 4\,KiB writes into an upper file via \code{mmap()}
fragments host VMAs, exhausts \code{vm.max\_map\_count} and serializing \code{mmap\_lock}.

\subsection{Motivation and Challenges}

These three bottlenecks share a single architectural root cause: existing
platforms virtualize memory snapshots inside the VMM while delegating layered
storage to per-sandbox host block devices, host clones, or host filesystems.
Unifying memory and layered storage at the VMM and KVM boundary resolves all
three together, while preserving unmodified guest kernels, filesystem
semantics, and standard virtio interfaces.
Realizing this co-virtualized architecture introduces three technical
challenges and corresponding design goals:
\begin{itemize}[topsep=2pt,itemsep=1pt,partopsep=1pt,parsep=1pt,leftmargin=10pt]
\item \textbf{C1 (Zero-setup layered DAX exposure):} \code{virtio-pmem}
expects a single contiguous backing region, whereas layered images span
hundreds to thousands of disjoint segments; flattening images destroys sharing,
while per-fork eager mapping reintroduces fork latency.
\sys must amortize immutable index and lower-file setup outside the fork
critical path and map segments lazily on demand so concurrent burst restores
proceed independently.
\item \textbf{C2 (Reclaimable, VMA-stable DAX write isolation):} Standard Linux
fault interfaces (\code{userfaultfd}, read-only KVM slots, \code{MAP\_PRIVATE})
cannot synchronously redirect a first store on a resident read-only lower page
into a private sparse upper file without splitting host VMAs or trapping writes
in unreclaimable anonymous RAM.
Leveraging the fact that DAX stores still traverse KVM's EPT translation path,
\sys must isolate per-sandbox writes in private upper files without modifying
host VMAs, supporting synchronous \code{fsync()}, transparent host page-cache
reclaim, and zero-exit post-eviction refaults.
\item \textbf{C3 (Amortized metadata and consistent chained fork reuse):}
Because pmem \code{struct page} descriptors reside in guest RAM and remain
mostly static after initialization, while dirty writes must become reusable
disk deltas, \sys must share initialized descriptors via RAM snapshot COW while
capturing matching RAM, device, and sparse-upper disk state into a reusable
layer stack without data copies, image repacking, anonymous-memory export, or
guest-visible layout changes.
\end{itemize}

\vspace{-3mm}
\section{\sys Design}
\label{sec:design}
\vspace{-1mm}
\subsection{Overview}
\label{sec:design-overview}

\begin{figure*}[t]
\centering
\includegraphics[width=0.8\linewidth]{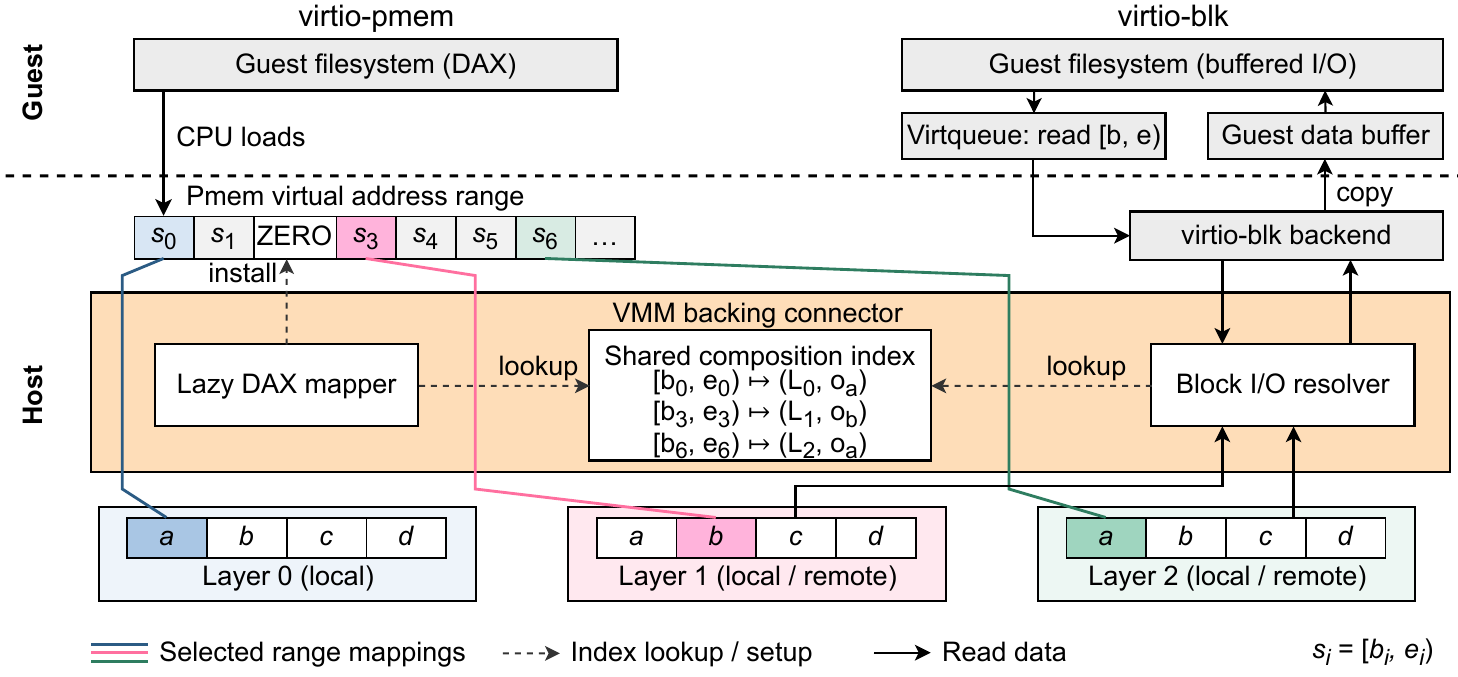}
\vspace{-4mm}
\caption{Read paths over the shared composition index. \code{virtio-pmem} maps
lower-file segments directly into a contiguous virtual address range for DAX;
\code{virtio-blk} resolves each read against the index and copies data into
guest buffers.}
\label{fig:indexed-image-mapping}
\vspace{-4mm}
\end{figure*}

\sys co-virtualizes a microVM's guest memory and layered rootfs at the
VMM and KVM boundary without modifying guest kernels, filesystems, or
virtio interfaces (Fig.~\ref{fig:intro}).
Instead of delegating layered storage to host block devices,
clones, or filesystem daemons (\S\ref{sec:background}), \sys maps both guest
RAM snapshots and read-only disk layers directly into the VMM's address space
and intercepts first disk writes in KVM.
Forked sandboxes share unmodified guest RAM via RAM COW and common
lower files via \code{virtio-pmem} DAX in the host page cache, while
each sandbox owns its VM and device state, private RAM COW pages, and a private
sparse upper file.

Across the \emph{fork--execute--capture--fork} lifecycle, \sys addresses C1--C3
with three mechanisms:
(1)~\emph{virtualizing layered storage} inside the VMM with a shared
composition index, lazy on-demand mapping, and a pre-VMM fork seed
(\S\ref{sec:design-storage}, C1);
(2)~\emph{file-backed write isolation} via KVM source-aware EPT routing that
redirects DAX stores into a private sparse upper file rather than unreclaimable
anonymous RAM (\S\ref{sec:file-cow}, C2); and
(3)~\emph{coordinated state reuse}, which amortizes pmem metadata through RAM
COW and seals private uppers in place as read-only layers for
subsequent forks (\S\ref{sec:design-reuse}, C3).
To preserve guest contracts across chained forks, the virtual-device
interface, guest RAM size, logical disk capacity, and pmem guest-physical
address (GPA) layout are fixed in the template and kept invariant on restore.

\vspace{-3mm}
\subsection{Virtualizing Layered Storage}
\label{sec:design-storage}

To address C1, \sys exposes disjoint layers as a \code{virtio-pmem/blk} disk inside a thin VMM backing connector.

\textbf{Immutable composition index.}
Because all sandboxes sharing a read-only layer stack resolve logical disk
offsets identically, \sys compiles the per-layer OverlayBD indexes~\cite{dadi,overlaybd}
once during image preparation into an immutable \emph{composition index}.
Each index entry, or \emph{segment}, maps a logical byte range $[b,e)$ either
to a lower file and starting offset $o$ (in the decoded lower view) or to
\code{ZERO}, with newer layers overriding older ones and adjacent contiguous
extents coalesced.
Unlike 512\,B sector-packed layers, \sys aligns layer extents (both
logical ranges and lower-file offsets) to 4\,KiB pages---matching 4\,KiB
guest filesystem blocks---so lower segments can be directly \code{mmap()}-ed.

Fig.~\ref{fig:indexed-image-mapping} shows how the VMM backing connector
serves both \code{virtio-pmem/blk} from this composition index,
% through narrow host-side file hooks (Section~\ref{sec:implementation}),
keeping
virtqueues, interrupts, and snapshots under VMM control.
For \code{virtio-blk} compatibility, the connector resolves reads across the private upper and shared composition indexes (still copying into guest buffers) and directs writes to the private sparse upper, updating the upper index.
For \code{virtio-pmem}, the connector intercepts only the VMM's backing mapping
setup and returns a contiguous host address range spanning the logical disk.
Because every sandbox maps the same lower file and offset read-only, sandboxes
share physical pages directly in the host page cache and bypass guest data
caching entirely.

\textbf{Lazy on-demand segment mapping.}
To avoid the per-fork eager-mapping cost shown in \S\ref{sec:background}, \sys
reserves the logical disk's host address space and installs segment mappings on
first access via userspace page-fault handling (\code{userfaultfd}~\cite{uffddocs}).
When a guest first reads an unresolved segment, the sandbox's fault handler
looks up the segment in the shared index, replaces that reservation with a
read-only shared mapping to the lower file (or zero backing), and wakes the
vCPU.
The key property is that first-touch faults install \emph{shared file backing}
rather than private copies; once mapped and resident, subsequent guest loads
execute through normal guest and KVM address translation with no VMM
intervention.
Both local decoded lower files and demand-loaded remote layers are supported
transparently beneath the host page cache.

\textbf{Pre-VMM fork seed.}
Forking a live VMM process is complex because of its worker threads and active
KVM/device state, whereas launching a fresh VMM process per fork repeats index
parsing and lower-file opens.
\sys avoids both costs with a single-threaded \emph{seed} process initialized
before the VMM starts: the seed loads the immutable composition index, opens
the shared lower files, and reserves the disk address range once without
creating a VM or private upper.
Each child sandbox forks from this seed, inheriting open lower files and sharing
index pages via process COW, and then independently creates its VM, private
upper, and fault handler with no cross-sandbox lock contention during burst
forks.

\vspace{-2mm}
\subsection{File-Backed Write Isolation}
\label{sec:file-cow}

To address C2 (\S\ref{sec:background}), \sys isolates DAX writes via
\emph{segment-based source-aware EPT routing} without
anonymous RAM or VMA splits.

\begin{figure}[t]
\centering
\includegraphics[width=\linewidth]{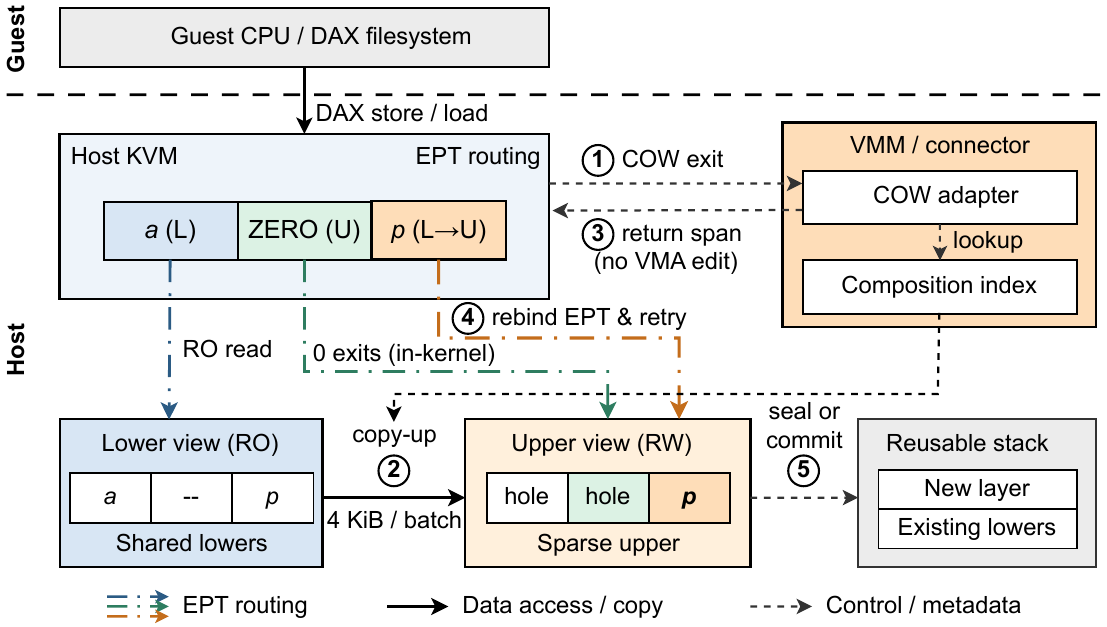}
\vspace{-5mm}
\caption{File-backed DAX COW via source-aware EPT routing (\code{L}:
\code{LOWER}, \code{U}: \code{UPPER}). First \code{LOWER} writes copy up and
rebind EPTs without VMA edits (\ding{172}--\ding{175}), \code{UPPER} ranges
stay in-kernel, and capture seals or commits the upper (\ding{176}).}
\label{fig:file-cow-workflow}
\vspace{-3mm}
\end{figure}

\textbf{Segment-based source-aware EPT routing.}
Beyond the limits of \code{MAP\_PRIVATE} and \code{mmap()} remapping
(\S\ref{sec:background}), existing Linux and KVM fault interfaces cannot
synchronously redirect a resident read-only disk page on a first guest store:
(i)~\code{userfaultfd} missing mode ignores resident pages,
(ii)~write-protection does not cover ordinary disk files
synchronously~\cite{uffddocs}, (iii)~KVM handles guest faults in-kernel without
delivering a host \code{SIGSEGV} to the VMM, and (iv)~read-only KVM memory
slots trap every subsequent write.

\sys therefore adds a small host KVM extension scoped only to COW-marked pmem
slots, without changing the guest kernel or virtio interfaces
(Fig.~\ref{fig:file-cow-workflow}).
Each COW slot binds two fixed host virtual views over the logical disk
capacity: the read-only \emph{lower view}, populated lazily by the segment
pager (\S\ref{sec:design-storage}), and a single writable
\code{MAP\_SHARED} \emph{upper view} mapped to the sandbox's private sparse
upper file.
Neither view is split during writes.
Inside KVM, a per-slot \code{maple\_tree} partitions guest-physical addresses
into coalesced \code{LOWER} (default) and \code{UPPER} ranges.

Because holes in the sparse upper file already read as zeros and allocate host
blocks on write, logical-zero segments in the composition index need no
copy-up.
When the VMM attaches the COW slot, \sys pre-seeds all complete logical-zero
segments (along with persisted overrides on resume) as \code{UPPER} in the
slot's \code{maple\_tree}.
On an EPT fault, KVM looks up the faulting page in this tree under RCU to
choose the backing view:
\begin{itemize}[topsep=2pt,itemsep=1pt,partopsep=1pt,parsep=1pt,leftmargin=10pt]
\item \emph{\code{UPPER} ranges} (pre-seeded logical-zero segments and
previously copied lower pages) map directly to the same offset in the
\emph{upper view}.
KVM installs an EPT entry pointing to the sandbox's private upper file, so
writes to new files, repeated overwrites, host writeback, and post-eviction
reloads all stay in-kernel with no VMM exits and no tree updates.
\item \emph{\code{LOWER} ranges} serve guest reads by mapping the EPT entry
read-only to the shared \emph{lower view} in the host page cache.
On the first write to a \code{LOWER} page, KVM traps before the store commits
and exits to the VMM~(\ding{172}).
The COW adapter looks up the source page in the composition index, copies the
original 4\,KiB lower page (or a sequential batch) to the same logical offset
in the sparse upper file, and records the override in the upper
index~(\ding{173}).
Without touching process VMAs, the adapter returns the copied span (page count)
to KVM~(\ding{174}).
KVM marks that range \code{UPPER} in the \code{maple\_tree}, rebinds its EPT
entry from the read-only lower view to the writable upper view, and retries the
faulting store~(\ding{175}).
Capture later flushes and seals or commits the upper into the reusable layer
stack~(\ding{176}, \S\ref{sec:design-reuse}).
\end{itemize}

Because the lower view stays read-only in host page tables, kernel permission
checks prevent an untrusted guest from writing to shared lowers.
When a \code{LOWER} range moves to \code{UPPER} on a slot that has served read
faults, KVM invalidates stale read-only EPT entries for that range and advances
its MMU invalidation sequence under \code{mmu\_lock}.
Any concurrent read fault on another vCPU that observes the prior \code{LOWER}
state then retries against the upper view instead of reinstalling a stale lower
translation.
KVM also forwards host \code{mmu\_notifier} invalidations on the upper view to
the matching guest-physical pages in $O(1)$ time per slot, keeping host reclaim
and writeback coherent with guest EPTs.
To prevent huge pages from straddling mixed ownership, KVM limits COW slots to
4\,KiB EPT mappings.

\begin{figure}[t]
\centering
\includegraphics[width=\linewidth]{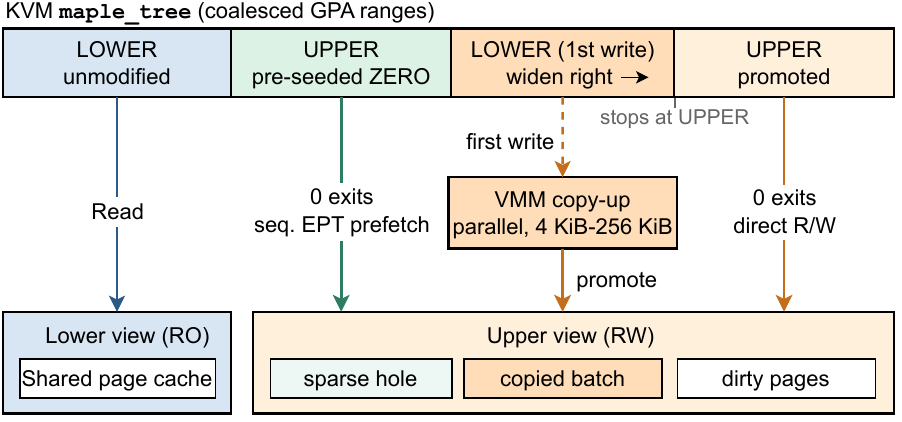}
\vspace{-6mm}
\caption{Segment-based EPT routing and adaptive batching. \code{UPPER} ranges
(including pre-seeded zeros) resolve in-kernel with sequential EPT prefetching,
while first \code{LOWER} writes adaptively batch copy-ups up to \code{UPPER}
boundaries.}
\label{fig:sparse-authority}
\vspace{-3mm}
\end{figure}

\textbf{Segment-based metadata, concurrency, and adaptive batching.}
Storing ownership as coalesced ranges rather than a flat per-page bitmap
keeps kernel metadata proportional to active modified extents instead of
virtual disk capacity.
On fork, a sandbox installs only the logical-zero segments precomputed once
in the fork seed, keeping kernel metadata small and slot setup fast even on
64\,GiB--1\,TiB logical disks.
Adjacent promoted ranges merge on insertion, so a sequential overwrite of
any length collapses into one tree entry.

Keeping both host views fixed avoids VMA fragmentation,
\code{vm.max\_map\_count} pressure, and \code{mmap\_write\_lock} contention on
writes, and separates copy-up from the read-only segment pager.
Across vCPUs, the COW adapter handles concurrent COW exits on disjoint
\code{LOWER} pages in parallel using in-flight range tracking without blocking
read paging; exits on the same page serialize briefly and promote idempotently
without overwriting prior guest stores.

To keep write amplification low on random I/O while matching block throughput
on sequential streams (Fig.~\ref{fig:sparse-authority}), \sys adapts fault
granularity to the access pattern.
On scattered random writes, the COW adapter copies 4\,KiB per \code{LOWER}
fault and KVM faults 4\,KiB at a time in \code{UPPER} ranges.
When consecutive faults form a sequential stream, the COW adapter widens
contiguous \code{LOWER} copy-ups up to 256\,KiB (stopping at \code{UPPER} or
in-flight boundaries), and KVM prefetches contiguous writable EPT entries
across promoted batches and pre-seeded \code{UPPER} ranges under RCU.

\textbf{Deferred upper-index completion.}
Because guest stores inside pre-seeded logical-zero segments stay in KVM and
never notify the VMM, \sys updates the sparse upper index in two phases.
During execution, overwritten \code{LOWER} pages are recorded in the upper
index as soon as copy-up completes.
On a guest \code{virtio-pmem} flush or capture pause, \sys drains in-flight
copy-ups, syncs upper-file data, and queries host sparse-file extent allocation
to find newly written ranges inside logical-zero segments before persisting the
upper index.
Discovered extents are clipped to logical-zero segments in the composition
index so host filesystem preallocation never masks uncopied lower data.
Recorded lower overrides stay indexed even if later overwritten with zeros so
stale lower bytes cannot reappear across restores or subsequent forks.

\vspace{-2mm}
\subsection{Coordinated State Reuse}
\label{sec:design-reuse}

To address C3 (\S\ref{sec:background}), \sys pairs memory snapshots and layer 
restacking to amortize DAX metadata for chained forking.

\textbf{Sharing pmem metadata via RAM snapshot COW.}
As quantified in \S\ref{sec:background}, fresh \code{virtio-pmem} attachment
allocates a full-capacity \code{struct page} descriptor array of size
$B = Cd/p$ in guest RAM (disk capacity $C$, descriptor size $d$, page size $p$;
16\,MiB/GiB for 4\,KiB pages).
By attaching pmem during template preparation and capturing the RAM snapshot
afterward, \sys shares this initialized descriptor array across all $N$ forked
sandboxes via RAM COW, reducing total metadata from $NB$ to
$B + \sum_{i=1}^{N} D_i$, where $D_i$ is child $i$'s private descriptor growth.
On \code{ext4} filesystem DAX (FS-DAX), standard \code{read()} and \code{write()} calls do not modify
data-page descriptors; only first-touch \code{mmap()} associations and page
pinning trigger descriptor COW~\cite{linuxdax}, keeping $D_i$ small in practice.
Sharing descriptors through RAM COW also lets \sys keep 4\,KiB lower copy-up, 
avoiding the 512$\times$ write amplification of
2\,MiB copy-ups; FS-DAX huge mappings alone do not deduplicate these
descriptors~\cite{vmemmapdedup}.

\textbf{Consistent capture and zero-copy restacking.}
Each forkable \sys snapshot (whether an initial template or a captured sandbox)
stores a warmed guest RAM image
(including its initialized pmem descriptors), saved vCPU and device state, an
immutable stack of disk lower layers, and the corresponding composition index
at a single consistency point.
During execution, a forked sandbox shares the parent RAM image via RAM COW and
shares read-only lower layers via lazy DAX while accumulating modifications in
private RAM pages and its private sparse upper file.
To capture that running sandbox into a reusable snapshot for subsequent
forks, \sys executes three steps:
(1)~while the sandbox runs, it copies the parent RAM snapshot into a new file;
(2)~it briefly pauses the VM, flushes the private upper file, writes only dirty
RAM pages into the new RAM snapshot, saves vCPU and device state, and completes
the upper index; and
(3)~it finalizes the private upper as a read-only disk layer and stacks it
above the existing lowers to form the updated composition index.
Child sandboxes then fork immediately, sharing the updated RAM image (with pmem
descriptors) and restacked lowers beneath a fresh private upper.

Because guest RAM, device state, and the DAX upper file are captured together
at one paused VM consistency point, in-flight guest \code{ext4} metadata and journal
state in the RAM snapshot match the exact DAX pages in the sealed upper file on
restore, preserving filesystem consistency across VM forks without running
\code{fsfreeze} inside the guest.
(Mounting a finalized disk layer standalone without its matching RAM snapshot
still requires guest-level quiescing and sync before capture.)

\sys supports two finalization modes during the pause window, differing in on-disk layout.
For fast local checkpoints and chained forks, \emph{seal} appends only the
completed index and trailer directly to the sparse upper file in place, with
zero payload copying or repacking; the sealed file becomes an immutable lower
layer immediately forkable by children, while continued execution proceeds on a fresh writable upper above it.
For cross-host distribution, \emph{commit} packs modified extents densely into a separate, portable,
content-addressed read-only layer without holes.
Both modes plug back into the same composition index without rootfs reconstruction.

\textbf{Host memory decomposition.}
Across $N$ forked sandboxes, aggregate host memory usage decomposes as
\vspace{-2mm}
\begin{equation}
\begin{split}
M_{\mathrm{host}} \approx {}& S_{\mathrm{lower}} + S_{\mathrm{snapshot}}
 + S_{\mathrm{support}}\\
 &+\sum_{i=1}^{N}\left(D_{\mathrm{RAM},i} + R_{\mathrm{upper},i}
 + P_i + V_i\right) + K,
\end{split}
\label{eq:memory}
\end{equation}
counting each physical cache page once.
Shared terms capture resident lower-file cache ($S_{\mathrm{lower}}$), the
shared RAM snapshot including initialized pmem descriptors
($S_{\mathrm{snapshot}}$), and shared index plus host-daemon memory such as the
fork seed ($S_{\mathrm{support}}$).
Per-sandbox terms capture private guest RAM including descriptor COW
($D_{\mathrm{RAM},i}$), resident private upper-file pages
($R_{\mathrm{upper},i}$), per-sandbox fault-handler and COW-adapter metadata
($P_i$), and remaining private VMM memory ($V_i$), while $K$ captures aggregate
host-kernel metadata.
Each pillar of \sys targets a distinct cost in Equation~\eqref{eq:memory}:
indexed DAX keeps read-only disk data in $S_{\mathrm{lower}}$ rather than
duplicating guest caches in $D_{\mathrm{RAM},i}$; coordinated RAM COW holds
pmem descriptors in $S_{\mathrm{snapshot}}$ rather than scaling them with $N$;
and file-backed DAX COW shifts writes from anonymous $D_{\mathrm{RAM},i}$ into
reclaimable, sealable $R_{\mathrm{upper},i}$.

\vspace{-3mm}
\section{Implementation}
\label{sec:implementation}
\vspace{-2mm}

We implement \sys on Linux/KVM (x86\_64, Linux~6.1 and~6.6) and unmodified
Firecracker, preserving its \code{virtio-pmem}, \code{virtio-blk}, and snapshot
device models.
The codebase comprises roughly 240~lines of~C in Linux/KVM for source-aware
DAX EPT routing and roughly 9,000~lines across a C/C++ \code{LD\_PRELOAD} backing
connector and a Rust control plane (image preparation, composition-index compilation, and snapshot orchestration).
Our 4\,KiB-aligned layers remain compatible with the OverlayBD index
format~\cite{overlaybd}; for remote or compressed layers, a read-only lower
backing service exposes each layer on demand as a FUSE file or a
\code{ublk} device beneath the host page cache.

\textbf{VMM backing connector and fork seed.}
Because \code{virtio-pmem} and \code{virtio-blk} interact with host backing
files through a narrow POSIX and KVM surface, the C/C++ connector attaches
transparently via \code{LD\_PRELOAD}~\cite{ldso} by intercepting only a small
set of standard calls: \code{mmap}, \code{msync}, and KVM \code{ioctl} for
\code{virtio-pmem}, and positional \code{pread}/\code{pwrite}/\code{fsync} for
\code{virtio-blk}.
Relying solely on this minimal, VMM-agnostic interface makes the connector
readily portable across unmodified VMMs beyond Firecracker (e.g., QEMU's
\code{aio=threads} backend~\cite{qemufileio}).
A sparse placeholder backing file preserves Firecracker's frozen device
identity and capacity on restore.
For \code{virtio-pmem}, the connector backs the read-only lower host virtual
address (HVA) range with kernel-originated \code{userfaultfd}
(UFFD)~\cite{uffddocs}, resolving faults against the composition index
and installing lower segments on demand via
\code{MAP\_SHARED|MAP\_FIXED}.
A pre-\code{main} \code{\_\_libc\_start\_main} hook initializes the single-threaded fork seed
before VMM threads spawn, precomputing the coalesced logical-zero segment list.
% serialized fork admission completes
% before each child creates and restores its VM.

\textbf{KVM source-aware EPT routing.}
The x86\_64 KVM extension targets 4\,KiB pages and adds a KVM capability, an
exclusive COW memory-slot flag, one per-VM \code{ioctl} (binding the slot's
fixed writable upper HVA and seeding its \code{maple\_tree} with logical-zero
and persisted \code{UPPER} ranges), and a \code{KVM\_RUN} COW exit carrying the
validated slot and 4\,KiB-aligned GPA.
After userspace copy-up returns the copied page count in \code{kvm\_run}, KVM
promotes the span, zaps stale read-only EPT entries via
\code{kvm\_zap\_gfn\_range} if the slot has served reads, prefetches batch EPTs, and retries the store; host \code{mmu\_notifier} invalidations on the upper
view forward in $O(1)$ time per COW slot under \code{kvm->srcu}.
The \code{virtio-blk} path requires neither UFFD nor this extension.

\textbf{Upper storage, capture, and failure handling.}
Each sandbox writes to an exclusive OverlayBD-compatible sparse upper file
(4\,KiB header and hybrid log-structured merge-tree (LSMT) index) guarded by a lifetime writer lock.
In userspace, the connector tracks live upper ownership with an on-demand
chunked sparse bitmap and bounded pending-index append buffer, coordinating
concurrent vCPU copy-ups via in-flight ranges and private futex waits without
blocking the UFFD pager.
On flush or capture, \sys drains copy-ups, runs \code{SEEK\_DATA}/\code{SEEK\_HOLE}
over logical-zero segments to complete deferred upper-index coverage, and syncs
the index and parent directory after upper data is durable (\S\ref{sec:file-cow}).
Capture pairs dirty-RAM diffing (swap off) with
either zero-copy in-place sealing (keeping the sparse upper as an immutable local layer, with continued
execution on a fresh upper) or compact layer commit (packing modified extents
for cross-host distribution while leaving the original upper intact).
Copy-up or mapping errors fail closed by terminating the affected VMM; teardown
stops vCPUs and deletes the COW slot (reclaiming KVM range state after an SRCU
grace period) before joining the UFFD thread and unmapping both views.
Seed loss blocks only new forks, and remote-backend loss affects only uncached
or evicted reads.
Load-time index validation and systemd/seccomp sandboxing (allowlisting the KVM
COW \code{ioctl} on the VMM thread) complement read-only lower mappings.

\textbf{Use of AI tools.}
We used ChatGPT and DeepSeek for debugging during development and deployment.

\vspace{-2mm}
\section{Evaluation}
\label{sec:evaluation}

\begin{figure*}[t]
  \centering
  \includegraphics[width=0.99\linewidth]{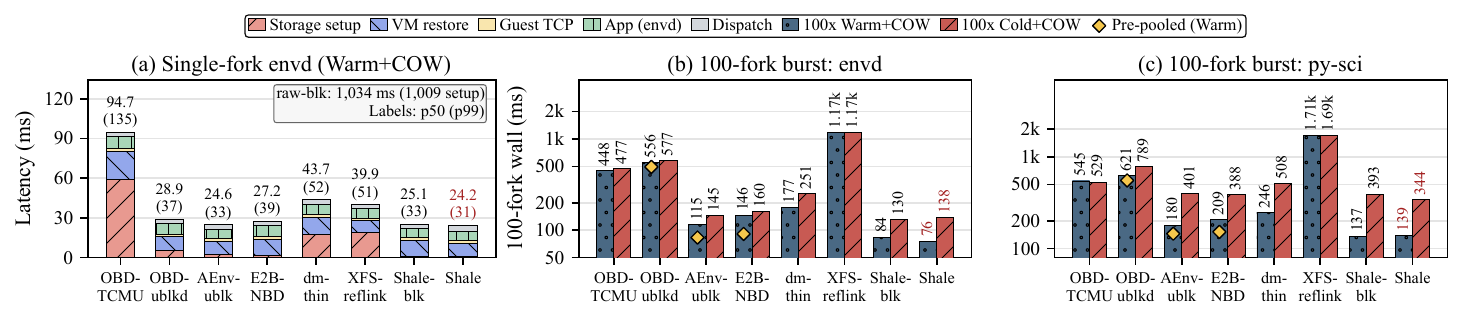}
  \vspace{-4mm}
  \caption{Fork latency on the 64\,GiB image:
  (a)~single warm-cache (Warm+COW) envd breakdown (p50/p99);
  (b--c)~100-fork Warm+COW and cold-cache (Cold+COW) envd/py-sci wall times
  ($\diamond$: pre-pooled OBD-ublkd/AEnv-ublk/E2B-NBD).}
  \label{fig:startup-latency}
  \vspace{-5mm}
\end{figure*}

We evaluate \sys on four questions:
(1)~Does in-VMM layering yield fast forks without hurting reads
(\S\ref{sec:eval-startup})?
(2)~Do RAM COW and DAX amortize metadata and raise density
(\S\ref{sec:eval-density})?
(3)~What are the write-throughput and memory tradeoffs of file-backed DAX COW
(\S\ref{sec:eval-writes})?
(4)~How efficiently does capture support chained forking
(\S\ref{sec:eval-capture})?

\vspace{-3mm}
\subsection{Experimental Setup}
\label{sec:eval-setup}

\textbf{Hardware and methodology.}
All runs use a dual-socket Xeon Silver~4314 server (64 logical CPUs,
192\,GiB RAM) on Linux~6.6 with our KVM EPT-routing patch,
4\,KiB pages, KSM disabled, and default KVM write tracking disabled.
MicroVMs run unmodified Firecracker with guest Linux~6.1.
Isolated I/O and mapping benchmarks pin to one NUMA node with warm lower.
Unless noted, we report 10-round medians.

\begin{table*}[t]
\centering
\footnotesize
\setlength{\tabcolsep}{5pt}
\renewcommand{\arraystretch}{0.95}
\caption{Evaluated storage stacks.}
\label{tab:baselines}
\begin{tabularx}{\textwidth}{@{}lllY@{}}
\toprule
Group & System & Virtio & Storage path and write isolation \\
\midrule
Daemon & OBD-TCMU~\cite{overlaybd,tcmudesign} & \code{blk} & \code{containerd/overlaybd}: TCMU daemon, per-VM \code{tcm\_loop} LUN, OverlayBD upper \\
 & OBD-ublk~\cite{overlaybd,ublkdesign} & \code{blk} & \code{containerd/overlaybd}: per-VM \code{ublk} backing process, OverlayBD upper \\
 & OBD-ublkd~\cite{overlaybd,ublkdesign} & \code{blk} & \code{containerd/overlaybd}: C++ \code{ublk} daemon (single-threaded control), OverlayBD upper$^\star$ \\
 & AEnv-ublk~\cite{agentenv} & \code{blk} & \code{kvcache-ai/AgentENV}: multi-threaded Rust \code{ublk} daemon, OverlayBD upper$^\star$ \\
 & E2B-NBD~\cite{e2bruntime} & \code{blk} & \code{e2b-dev/runtime}: NBD daemon over flattened base, sparse COW overlay$^\star$ \\
\addlinespace[2pt]
Host clone & dm-thin~\cite{dmthin} & \code{blk} & Host Device Mapper 64\,KiB thin-provisioning snapshots over flattened base \\
 & XFS-reflink~\cite{xfsreflink,ficlone} & \code{blk} & Host XFS \code{FICLONE} reflink clones over flattened base (XFS-blk in \S\ref{sec:eval-capture}) \\
\addlinespace[2pt]
DAX & XFS-pmem & \code{pmem} & Host XFS \code{FICLONE} reflink clones exposed directly over \code{virtio-pmem} \\
 & Pmem+OvlFS & \code{pmem}+\code{blk} & Guest OverlayFS combining read-only \code{virtio-pmem} lower + \code{virtio-blk} upper \\
 & Anon-DAX & \code{pmem} & \code{MAP\_PRIVATE} DAX COW in anonymous host RAM + exit dirty export \\
\addlinespace[2pt]
Ours & \sys-blk & \code{blk} & In-VMM shared composition index over \code{virtio-blk}, OverlayBD upper \\
 & \sys & \code{pmem} & In-VMM shared composition index over \code{virtio-pmem}, KVM EPT-routed file-backed COW \\
\bottomrule
\multicolumn{4}{@{}p{\textwidth}@{}}{\scriptsize $^\star$Evaluated both unpooled and pre-pooled inside the measured cgroup.}
\end{tabularx}
\vspace{-5mm}
\end{table*}

\textbf{Baselines.}
Table~\ref{tab:baselines} lists all stacks in figure order, built from open-source implementations or their core storage component.
We call all \code{virtio-blk} stacks \emph{buffered block baselines} (including
\sys-blk), and the first two groups \emph{daemon and host-clone baselines}.
For matched 4\,KiB allocation and durability, we disable transparent huge
pages where needed (host Anon-DAX and guest mounted \code{ext4};
\S\ref{sec:eval-writes}) and enforce genuine host-disk flushes on baselines
that otherwise buffer or omit flushes.

\vspace{-3mm}
\subsection{Fork Latency and Layer Virtualization}
\label{sec:eval-startup}

\textbf{Eliminating host storage setup on single forks and bursts.}
Fig.~\ref{fig:startup-latency} measures end-to-end fork latency (request
release to HTTP~201) on a widely used 64\,GiB, 35-layer code-interpreter image~\cite{e2bcodeinterp} (2\,vCPUs,
pre-built network slots; 2\,GiB usable RAM + 1\,GiB for pmem
\code{struct page}) for envd readiness and py-sci (warmed Python~3.13 importing
8 scientific libraries plus a 5-library compute).
On single warm-cache envd forks (Fig.~\ref{fig:startup-latency}(a)), \sys
achieves 24.2\,ms p50 (30.7\,ms p99), beating XFS-reflink, dm-thin, and
OBD-TCMU by 1.65$\times$--3.91$\times$.
Centralized daemons (OBD-ublkd, AEnv-ublk, E2B-NBD) avoid per-VM process
startup and narrow this gap to 1.02$\times$--1.19$\times$, yet \sys still posts
the lowest storage setup (1.09\,ms) and edges out \sys-blk.
% Hoisting index parsing and lower opens into the fork seed
% (\S\ref{sec:design-storage}, C1) leaves only VM restore, TCP, and \code{envd}
% on the critical path, while COW slot binding (\S\ref{sec:file-cow}) matches RO
% DAX on isolated restore within 1\%.

Under 100-fork bursts (Figs.~\ref{fig:startup-latency}(b--c)), daemon and
host-clone baselines serialize on \code{FICLONE} locks (XFS-reflink),
single-threaded daemon queues (OBD-ublkd), or per-VM device attachment
(AEnv-ublk, E2B-NBD).
With fork-seed inheritance, \sys finishes 100 warm-cache envd forks in
75.7\,ms, beating unpooled daemon and host-clone baselines by
1.51$\times$--15.4$\times$ and edging out \sys-blk.
Pre-pooling helps multi-threaded daemons, yet \sys still leads pre-pooled
centralized daemons by 1.09$\times$--6.53$\times$ on envd (1.73$\times$--2.11$\times$
less RAM) and 1.04$\times$--3.96$\times$ on py-sci (23\%--32\% less RAM), while
beating unpooled daemon and host-clone baselines by 1.29$\times$--12.3$\times$
and matching \sys-blk on py-sci.
With cold host caches, \sys finishes 100 envd forks in
137.5\,ms (beating all unpooled baselines; within 2\%--9\% of pre-pooled
AEnv-ublk, E2B-NBD, and \sys-blk) and beats every baseline on py-sci by
8.3\%--30.8\% on single forks and 8.0\%--79.7\% under bursts.
Buffered \code{virtio-blk} locks $\sim$165\,MiB of warmed shared-library and
bytecode pages in the RAM snapshot (50\%--54\% more non-descriptor RAM than \sys),
forcing extra cold re-faults.

\begin{figure*}[t]
  \centering
  \includegraphics[width=0.96\linewidth]{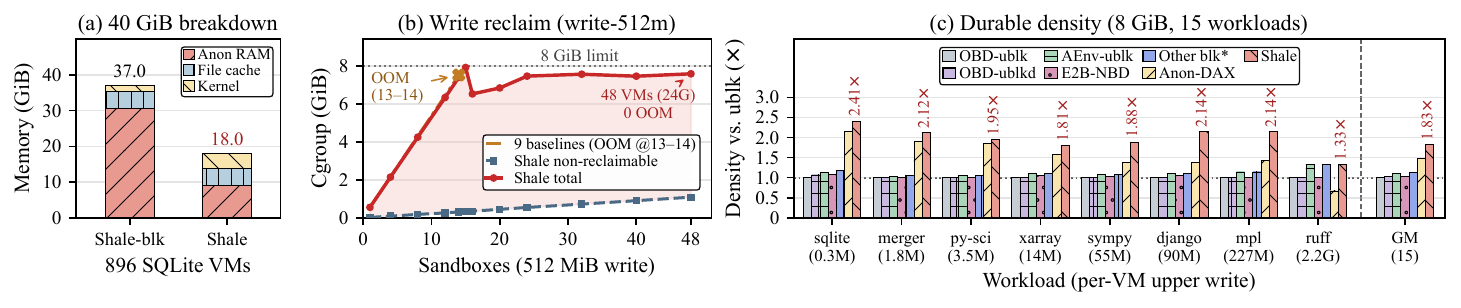}
  \vspace{-5mm}
  \caption{Sharing, reclamation, and density: (a)~40\,GiB breakdown at 896
  SQLite VMs, (b)~8\,GiB reclaim on 512\,MiB/VM (write-512m; 9 baselines OOM
  at 13--14), and (c)~8\,GiB durable density vs.\ OBD-ublk (8 by write size +
  15-task GM; merger: multi-source-data-merger, mpl: Matplotlib; Other blk*:
  \sys-blk, tying OBD-TCMU/dm-thin/XFS-reflink on 10/15, within 3\%).}
  \label{fig:density-reclaim}
  \vspace{-4mm}
\end{figure*}

\textbf{RAM COW, lazy-mapping, and fork-seed ablations.}
Without a RAM snapshot, initializing 1\,GiB of \code{struct page} per VM
($\sim$1\,s) makes 100 fresh-booted \sys VMs up to 3$\times$ slower and nearly
10$\times$ larger in memory than fresh buffered block baselines.
Co-designing DAX with RAM COW amortizes descriptor setup and library imports,
cutting 100-VM \sys memory by 139$\times$, envd burst time by 46$\times$, and
single py-sci startup by $>$80$\times$ (to 42.7\,ms) over fresh-booted \sys.
To isolate C1 (\S\ref{sec:design-storage}), a KVM microbenchmark on a 3-layer,
128\,MiB, 2,056-segment image shows that lazy \code{userfaultfd} mapping skips
untouched segments, cutting sparse 4\,KiB first-read latency by 4.4$\times$ and
100-child bursts by 2.3$\times$ over per-fork eager \code{mmap()} (matching an
eager seed).
Conversely, full-image scans incur one fault per segment (1.5$\times$ slower
than eager mapping), confirming that lazy mapping targets sparse working sets.
On a 13-segment microbenchmark, the fork seed cuts single map-ready latency by
32.8\% and 100-child bursts by 6.4\% over unseeded forks, where KVM VM creation dominates.

\textbf{Read performance.}
Once mapped, DAX reads traverse hardware EPTs directly into the shared host
page cache.
On a 33-layer, 8\,GiB image (520 segments), repeat scans match a flattened
image within 0.22\% sequentially and 0.66\% randomly, while first-touch
\code{userfaultfd} faults add 2.6\%--3.5\%.
Under guest \code{fio}, \sys incurs $<$0.2\% \code{LD\_PRELOAD} overhead and
beats OBD-ublk and OBD-TCMU by $\sim$5$\times$ on 4\,KiB random reads by
bypassing virtqueue and daemon round trips.

\vspace{-3mm}
\subsection{Memory Sharing and Sandbox Density}
\label{sec:eval-density}

\begin{table}[t]
\centering
\footnotesize
\setlength{\tabcolsep}{3.0pt}
\caption{Max concurrent sandboxes meeting periodic-request latency SLOs within 40\,GiB
(\sys\,/\,\sys-blk).}
\label{tab:capacity-40g}
\begin{tabular*}{\linewidth}{@{\extracolsep{\fill}}lrrrr@{}}
\toprule
Workload (SLO) & Sandboxes & Ratio & Kernel (GiB) & p99 (ms)\tabularnewline
\midrule
Idle (ready) & 7,005 / 12,370 & 0.57$\times$ & 29.39 / 20.68 & ---\tabularnewline
SQLite (1\,s) & \textbf{2,304} / 896 & \textbf{2.57$\times$} & 10.81 / 1.71 & 132 / 171\tabularnewline
DuckDB Q1 (5\,s) & \textbf{352} / 112 & \textbf{3.14$\times$} & 2.09 / 0.36 & 1,991 / 1,936\tabularnewline
Compress (1\,s) & \textbf{2,048} / 1,024 & \textbf{2.00$\times$} & 9.66 / 1.96 & 553 / 424\tabularnewline
Graph BFS (1\,s) & 1,920 / \textbf{2,048} & 0.94$\times$ & 8.64 / 3.52 & 103 / 102\tabularnewline
\bottomrule
\end{tabular*}
\vspace{-4mm}
\end{table}

\textbf{Amortizing pmem descriptors via RAM COW.}
Guest page-table walks and host frame accounting on a 23\,MiB SQLite read
across 1--128\,GiB \code{ext4} FS-DAX images validate the descriptor model
$B + \sum_{i=1}^{N} D_i$.
Because FS-DAX \code{read()} calls do not mutate data-page descriptors, the
descriptor array ($B = Cd/p$) stays shared in the RAM snapshot: each \sys child
privatizes a constant 244--256\,KiB as disk capacity scales 128$\times$,
cutting unique descriptor RAM across 10 concurrent 128\,GiB forks by 90.0\%
over fresh attachment.
Across seven SeBS and E2B~\cite{sebsworkloads,e2bcookbook} workloads (1\,GiB
rootfs), \code{read()} tasks privatize $<$256\,KiB, while SQLite
\code{mmap()}~\cite{sqlitemmap} raises private descriptor growth to 624\,KiB
once with no further growth.

\textbf{Read-heavy SLO density and kernel-metadata crossover.}
Table~\ref{tab:capacity-40g} reports maximum concurrent sandboxes meeting
latency service-level objectives (SLOs) within 40\,GiB (1\,vCPU, 1\,GiB RAM, 5\,GiB image;
417\,KiB--182\,MiB inputs; Equation~\eqref{eq:memory}).
On data-reading workloads, \sys raises density over \sys-blk by
2.00$\times$--3.14$\times$, cutting per-VM memory growth by 59\% (SQLite) and
69\% (DuckDB~Q1).
At 896 SQLite VMs (Fig.~\ref{fig:density-reclaim}(a)), both share lower layers
in host page cache, while eliminating guest page cache cuts anonymous RAM by
70\% and halves total memory.
Conversely, per-VM pmem mappings and EPTs raise \sys's host kernel metadata
($K$) by 2.5$\times$ over \sys-blk (4.30 vs.\ 1.71\,MiB/VM idle).
Thus \sys-blk fits more Idle and minimal-I/O Graph~BFS VMs, whereas guest-cache
savings outweigh kernel metadata once per-VM reads reach tens of MiB.

\begin{figure*}[t]
  \centering
  \includegraphics[width=0.95\linewidth]{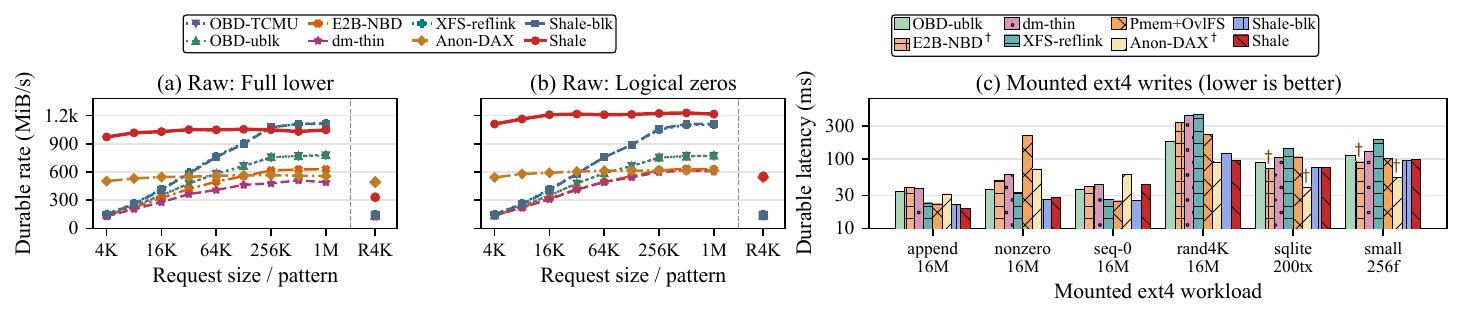}
  \vspace{-5mm}
  \caption{File-backed DAX COW writes: (a--b)~durable 256\,MiB raw throughput
  (\code{O\_DIRECT}, queue depth~1, 4\,KiB--1\,MiB and R4K) on full-lower/zero
  layouts; (c)~six \code{ext4} workloads (E2B-NBD$^\dagger$/Anon-DAX$^\dagger$
  omit per-transaction flushes).}
  \label{fig:writes-merged}
  \vspace{-3mm}
\end{figure*}

\textbf{Write reclamation and durable density within 8\,GiB.}
To validate write reclaimability, Fig.~\ref{fig:density-reclaim}(b) runs a
durable 512\,MiB write + \code{fsync()} per VM (write-512m) on a 64\,GiB image
under an 8\,GiB swap-off cgroup~v2 limit.
All nine baselines (all eight buffered block baselines plus Anon-DAX) hit
cgroup OOM at 13--14 VMs because Anon-DAX 
% (\code{MAP\_PRIVATE} COW)
and
buffered block stacks (guest page cache) trap writes in unreclaimable anonymous
RAM.
Routing writes to reclaimable upper-file page cache lets \sys reach the 48-VM
test ceiling in all rounds ($>$3.4$\times$ higher density).
Beyond 15 VMs, cgroup reclamation evicts older upper pages to 0\,MiB with
steady write latency and 23.1\,MiB/VM non-reclaimable RAM.
% live readback checks refault transparently in the kernel with zero byte errors
% or OOMs.

Across 15 durable workloads (3 micro-apps e.g.\ sqlite, py-sci, 4
Terminal-Bench e.g.\ merger, and 7 SWE-bench e.g.\ xarray--Ruff;
Fig.~\ref{fig:density-reclaim}(c)), \sys ranks first or tied-first on all 15
via two gains.
First, buffered block baselines pin 22--491\,MiB/VM in guest page cache
(vs.\ $<$5\,MiB in \sys); although centralized daemons cut daemon memory over
per-VM OBD-ublk, guest cache duplication still caps every block stack.
\sys thus achieves 1.66$\times$--1.79$\times$ higher geometric-mean density
than the centralized daemons (up to 2.26$\times$ per workload) and 1.61$\times$ higher than
the remaining four buffered block baselines (OBD-TCMU, dm-thin, XFS-reflink,
\sys-blk; 1.30$\times$--2.07$\times$ on the 14 non-Ruff workloads).
Second, comparing \sys to Anon-DAX (also FS-DAX) isolates file-backed
reclaimability: as writes grow from light tasks to heavy builds (SymPy, Django,
Matplotlib, Ruff), Anon-DAX's unreclaimable footprint scales linearly, widening
\sys's lead from 1.05$\times$--1.16$\times$ to 1.36$\times$--1.55$\times$ and
reaching 2.00$\times$ on Ruff.
On Ruff, \sys ties the highest-density buffered block baselines at 4 VMs only
because a fifth VM narrowly exceeds 8\,GiB, while using 17\% less
non-reclaimable RAM.
% (2.0$\times$--2.1$\times$).

\vspace{-3mm}
\subsection{File-Backed DAX COW Writes}
\label{sec:eval-writes}

\begin{figure*}[t]
  \centering
  \includegraphics[width=0.98\linewidth]{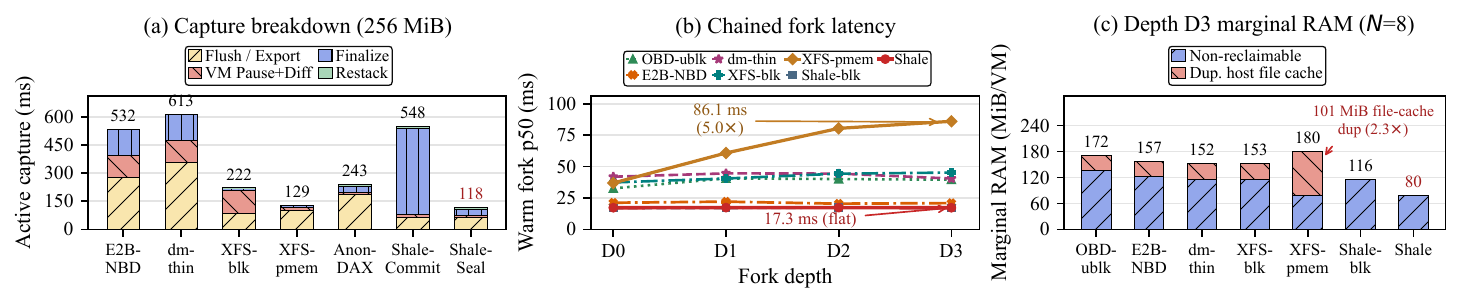}
  \vspace{-5mm}
  \caption{Capture and chained forking (64\,GiB image; XFS-blk/XFS-pmem:
  XFS-reflink over \code{virtio-blk}/\code{pmem}): (a)~256\,MiB active capture,
  (b)~warm-cache fork p50 across D0--D3 (Django), and (c)~D3 marginal RAM at 8 VMs.}
  \label{fig:capture-multigen}
  \vspace{-4mm}
\end{figure*}

\textbf{Raw-device write throughput and retained anonymous RAM.}
Figs.~\ref{fig:writes-merged}(a--b) report durable 256\,MiB \code{O\_DIRECT}
queue-depth-1 first-write throughput (with \code{fsync()}/NVMe flush, or exit
export for Anon-DAX) across 9 sequential sizes (4\,KiB--1\,MiB), 4\,KiB random
writes (R4K), and 3 lower layouts (30 configurations).
On small sequential ($\le$128\,KiB) and random writes, \code{virtio-blk} incurs
a virtqueue exit and host/daemon round trip per request, whereas \sys uses
direct CPU stores with adaptive copy-up (up to 256\,KiB) and 64-entry EPT
prefetching ($\sim$64$\times$ fewer faults; zero VMM exits on logical zeros).
\sys beats OBD-TCMU, OBD-ublk, E2B-NBD, and dm-thin across all 30
configurations by 6.6$\times$--8.2$\times$ at 4\,KiB, 2.3$\times$--4.2$\times$
on random 4\,KiB, and 1.3$\times$--2.1$\times$ at 1\,MiB.
% (where NBD socket draining and COW-cache sync limit \code{E2B-NBD}).
On 256\,KiB--1\,MiB sequential writes over full-lower and 50/50 layouts,
amortized \sys-blk and XFS-reflink writes skip reading prior lower bytes and
exceed \sys by 1.3\%--12.6\% (\sys wins 24/30); on logical zeros,
pre-seeded \code{UPPER} ranges skip copy-up so \sys leads every baseline.
Against Anon-DAX, \sys wins 28/30 configurations (up to 2.0$\times$ faster)
because Anon-DAX's KVM dirty-page logging forces 4\,KiB faults plus exit export;
Anon-DAX's in-kernel COW leads only on full-lower and 50/50 random 4\,KiB by
1.22$\times$--1.48$\times$ (where \sys still beats every buffered block
baseline by 2.2$\times$--2.6$\times$).
% Per-VM process-memory accounting after a 256\,MiB write confirms the
% ownership shift (Equation~\eqref{eq:memory}):
Moreover, \sys retains 0.02--0.07\,MiB of anonymous RAM, versus 256.0\,MiB for
Anon-DAX, 16.1\,MiB for OBD-ublk, $\sim$16\,MiB of driver I/O buffers for
OBD-TCMU~\cite{tcmudesign,ublkdesign}.

\textbf{4\,KiB sparse allocation and mounted \code{ext4} writes.}
On mounted 1\,GiB \code{ext4} FS-DAX, disabling guest transparent huge pages
(\code{PR\_SET\_THP\_DISABLE} or \code{CONFIG\_TRANSPARENT\_HUGEPAGE=n})
prevents Linux~6.1 from promoting a 4\,KiB \code{MAP\_SHARED} write into a
2\,MiB fault (512$\times$ amplification), restoring 4\,KiB allocation and
cutting host upper-file growth by 39.6$\times$ and latency by 5.9$\times$.
Across eight mounted-\code{ext4} workloads (six in
Fig.~\ref{fig:writes-merged}(c)), \sys beats dm-thin on all eight and beats
XFS-reflink, Pmem+OvlFS, OBD-ublk, and OBD-TCMU on seven of eight, exposing
each baseline's write penalty.
Pmem+OvlFS copies a whole lower file on write open,
% ($>$200\,ms and +128\,MiB even for a 4\,KiB write to a 128\,MiB file),
slowing lower-file writes by 1.40$\times$--8.07$\times$ vs.\ \sys and tripling
upper allocation on 200-tx SQLite (sqlite-200tx).
On scattered 4\,KiB writes (rand4K-16M), host-clone baselines slow sharply:
XFS fragments its COW and refcount B-trees on \code{fsync()} (4.65$\times$
slower than \sys) and dm-thin suffers 16$\times$ write amplification on 64\,KiB chunks
(4.46$\times$ slower).
Userspace block daemons also lag \sys on rand4K-16M by 3.62$\times$ (E2B-NBD)
and 1.91$\times$--2.51$\times$ (OBD-ublk, OBD-TCMU).
Against Anon-DAX, \sys is 1.40$\times$--2.64$\times$ faster on all four
contiguous workloads while avoiding 16--64\,MiB of anonymous RAM; Anon-DAX and
E2B-NBD beat \sys on sqlite-200tx and 256 small files (small-256f) only by
omitting per-transaction NVMe flushes ($\dagger$ in
Fig.~\ref{fig:writes-merged}(c)).
Disabling huge-page DAX faults carries one tradeoff: without delayed
allocation, filling a 16\,MiB \code{MAP\_SHARED} hole (seq-0-16M) forces 4,096
synchronous 4\,KiB guest \code{ext4} allocations, making \sys
1.1$\times$--1.7$\times$ slower than buffered block baselines (yet 1.40$\times$
faster than Anon-DAX, confirming guest \code{ext4} overhead rather than host
COW).
% In contrast, standard \code{write()} appends and lower-file overwrites bypass
% hole faults and outperform all external and COW baselines.

\vspace{-3mm}
\subsection{Capture and Chained Forking}
\label{sec:eval-capture}

\textbf{Scale and capture phase analysis.}
Across multiple rounds at 100 and 500 concurrent VMs under systemd and seccomp
(thousands of \emph{fork--execute--capture--fork} cycles), every VM writes to
its rootfs, captures its upper as a read-only layer, and forks a child, passing
all readback, isolation, and teardown checks.
Across 16--256\,MiB of dirty state (256\,MiB breakdown in
Fig.~\ref{fig:capture-multigen}(a)),
% (75\% new files, 25\% lower-file overwrites, and
% 16\,MiB of guest heap; 123 trials),
we evaluate in-place sealing (\sys-Seal) and compact commit (\sys-Commit).
First, on buffered \code{virtio-blk} (E2B-NBD, dm-thin, XFS-blk), disk writes
dirty an equal volume of guest page cache in RAM, forcing Firecracker's diff snapshot to
write those pages twice during VM pause and inflating pause-and-diff to
9.3$\times$ that of \sys-Seal at 256\,MiB (119--121\,ms vs.\ 13.0\,ms).
Bypassing guest page cache and copying the parent RAM snapshot asynchronously
keeps \sys-Seal's pause-and-diff flat at 11.3--13.0\,ms.
Second, because writes already live in the sparse upper file, \sys-Seal needs
only an upper \code{fsync()}, sub-millisecond
\code{SEEK\_DATA}/\code{SEEK\_HOLE} index completion ($<$0.2\,ms even across
16,384 4\,KiB files), constant-time sealing, and restacking, whereas E2B-NBD
incurs a 4.4$\times$ slower flush and 4.5$\times$ slower layer finalization
than \sys-Seal.
At 256\,MiB dirty data, \sys-Seal achieves the lowest pause-and-flush latency
(76.3\,ms, 1.5$\times$--6.2$\times$ faster than all baselines) and active capture time
(118.3\,ms), outperforming XFS-pmem by 1.09$\times$, XFS-blk and Anon-DAX by
1.88$\times$--2.05$\times$, and E2B-NBD, \sys-Commit, and dm-thin by
4.50$\times$--5.18$\times$ (\sys-Commit trades higher finalization latency for
compact, content-addressed portability).

\textbf{Chained coding-agent fork workflow.}
Figs.~\ref{fig:capture-multigen}(b--c) evaluate a four-step offline Django
SWE-bench chain (D0 $\to$ D1 repo setup $\to$ D2 patch/test $\to$ D3
commit/test; 39 layers, 1,834 segments at D3), showing why reflinked XFS-pmem
cannot replace \sys.
First (\emph{fork latency}), loading a compact sorted index once in the fork
seed keeps \sys's warm-cache fork p50 flat at 17.3\,ms across D0--D3 (matching
\sys-blk, 1.21$\times$ faster than flattened E2B-NBD, and
2.3$\times$--2.6$\times$ faster than OBD-ublk, dm-thin, and XFS-blk), whereas
COW B-tree fragmentation slows XFS-pmem by 2.3$\times$ from D0 to D3 (37.0 to
86.1\,ms; 5.0$\times$ slower than \sys at D3).
Second (\emph{host cache sharing at 8 VMs}), \sys maps shared host inodes
across generations to hold marginal file cache at $\le$3.8\,MiB/VM (0\,MiB at
D2--D3) and total marginal RAM at 79.6\,MiB/VM at D3 (99.97\%--99.999\%
descriptor sharing).
XFS-pmem matches \sys's non-reclaimable RAM via RAM COW (78.7 vs.\
79.4\,MiB/VM at D3), but per-VM reflink inodes duplicate 94--113\,MiB/VM of
host file cache (101\,MiB at D3), raising marginal RAM to
2.2$\times$--2.4$\times$ that of \sys.
Buffered block baselines instead duplicate guest page cache in non-reclaimable
RAM, letting \sys cut marginal RAM by 1.4$\times$--1.8$\times$ over \sys-blk
and 1.9$\times$--3.0$\times$ over the daemon and host-clone baselines across
D0--D3.
Third (\emph{cross-depth I/O}), compiled index lookup and EPT routing keep
cold-base reads, warm D1 reads, and 4\,KiB D1 overwrites constant across
D0--D3, with \sys's overwrites beating buffered block baselines by
3.15$\times$--4.31$\times$ (3.75$\times$ over E2B-NBD) and XFS-pmem by
$\sim$1.4$\times$.

\vspace{-3mm}
\section{Related Work}
\label{sec:related}
\vspace{-2mm}

\textbf{Layered container and microVM storage.}
DADI and OverlayBD introduce block-level layer composition and lazy remote
fetching~\cite{dadi,overlaybd,acceleratedimage}.
AgentENV (\code{ublk}), E2B (NBD), and DeepSeek attach disks via per-VM host
block devices~\cite{agentenv,e2bruntime,deepseekdsec,tcmudesign,ublkdesign};
centralized or pre-pooled daemons still stall bursts or add daemon memory while
duplicating data in guest caches.
\code{vhost-user-blk} avoids per-VM host devices via an external queue
backend~\cite{vhostuserprotocol,firecrackervhostuser}, but needs
\code{MAP\_SHARED} guest memory that breaks \code{MAP\_PRIVATE} RAM COW and
still fills guest caches.
Microsandbox composes EROFS layers in an in-process VMDK backend with RAM COW
and disk rollover~\cite{microsandbox}, while CubeSandbox and Kata use
\code{XFS-reflink} or \code{dm-thin} on flattened images~\cite{cubesandbox,kata};
these clones still pay fork setup and write fragmentation, and distinct reflink
inodes cannot share host page cache over \code{virtio-pmem}.
\sys composes layers at the VMM boundary for \code{virtio-blk} and lazy
\code{virtio-pmem} DAX, sharing host cache without per-VM devices or
\code{MAP\_SHARED} RAM.

\textbf{Snapshot microVMs and DAX rootfs.}
Firecracker isolates microVMs~\cite{firecracker}, and SOCK, Catalyzer, REAP,
and FaaSnap speed startup via templates, prefetching, and RAM
COW~\cite{sock,catalyzer,reap,faasnap}; \sys extends RAM COW to amortize guest
pmem \code{struct page} descriptors.
RunD and RunD-V pair templates with \code{virtio-fs} DAX and guest
OverlayFS~\cite{rund,rundv,virtiofs}, adding FUSE overhead, DAX-window
negotiation, and a wider attack surface (\code{virtio-fs} is also absent in
Firecracker~\cite{firecrackerfaq}).
TrEnv and TrEnv-X pair read-only \code{virtio-pmem} lowers with a writable
\code{O\_DIRECT} block upper via guest
OverlayFS~\cite{trenv,trenvvm,overlayfsdocs}, incurring whole-file copy-up,
block fallback, and one pmem device per lower layer.
\sys exposes arbitrary layer stacks behind one \code{virtio-pmem} device with
4\,KiB file-backed COW at the VMM/KVM boundary.
\textbf{Scope.}
Unlike systems for cross-host RAM paging, general DMA COW, power-loss
transactions, or side-channel-hardened sharing, \sys targets single-host
density and chained fork reuse within standard microVM isolation.

\vspace{-3mm}
\section{Conclusion}
\label{sec:conclusion}
\vspace{-2mm}

We present \sys, a co-virtualized microVM architecture that unifies memory
snapshots, virtual-device state, and layered rootfs at the VMM and
KVM boundary without modifying guest kernels or standard virtio interfaces.
By combining a shared in-VMM composition index and fork seed, source-aware EPT
routing over fixed lower and upper views, and coordinated RAM-snapshot COW with
in-place upper sealing, \sys supports fast, high-density, chained
sandbox forking with reclaimable file-backed writes.
Evaluated on Linux/KVM and Firecracker across real-world
sandbox workloads, \sys consistently outperforms existing layered block and
DAX baselines in fork latency, concurrent
sandbox density under memory pressure, and durable write throughput.
% In future work, we plan to reduce per-VM kernel page-table metadata via shared
% or huge-page EPT mappings for homogeneous regions and extend \sys to cross-host
% chained forking.
% We will anonymously open-source the \sys code.

% References may extend beyond the official 12-page submission body; appendices
% may not use this exemption. This working copy is not page-limit compliant;
% recheck the compiled body boundary after substantive edits.
% \clearpage
\bibliographystyle{plain}
\bibliography{references}
\end{document}